\documentclass[journal]{IEEEtran}

\usepackage{amsmath,amssymb,amsfonts,amsthm}
\usepackage{graphicx}
\usepackage{xcolor}
\usepackage{enumitem}
\usepackage{algorithm}
\usepackage{algorithmic}

\usepackage{bm}
\usepackage{hyperref}
\usepackage{booktabs}
\usepackage{multirow}
\usepackage{dblfloatfix}
\usepackage{cite}
\usepackage{float}

\usepackage{amsmath,amsfonts,bm}

\def\1{\bm{1}}

\def\vg{{\bm{g}}}

\def\vq{{\bm{q}}}
\def\vr{{\bm{r}}}

\def\vt{{\bm{t}}}
\def\vu{{\bm{u}}}
\def\vv{{\bm{v}}}

\def\vx{{\bm{x}}}
\def\vy{{\bm{y}}}
\def\vz{{\bm{z}}}

\def\mF{{\bm{F}}}

\def\mI{{\bm{I}}}

\def\mP{{\bm{P}}}

\DeclareMathAlphabet{\mathsfit}{\encodingdefault}{\sfdefault}{m}{sl}
\SetMathAlphabet{\mathsfit}{bold}{\encodingdefault}{\sfdefault}{bx}{n}

\def\gE{{\mathcal{E}}}

\def\gL{{\mathcal{L}}}

\def\gP{{\mathcal{P}}}

\newcommand{\R}{\mathbb{R}}

\DeclareMathOperator*{\argmin}{arg\,min}

\renewcommand{\eqref}[1]{\textup{(\ref{#1})}}
\newcommand{\T}{\top}

\setlist{nosep,leftmargin=14pt}
\makeatletter\g@addto@macro\@floatboxreset{\normalcolor}\renewcommand\floatc@ruled[2]{\normalcolor{\@fs@cfont #1} #2\par}\makeatother 

\newcommand{\norm}[1]{\left\lVert#1\right\rVert}

\title{Fast and Memory-Efficient Optimization of Implicit Neural Representations for 3D CT Reconstruction with Voxel-Based Projectors}

\author{Mahrokh Najaf and Gregory Ongie
\thanks{This work was supported in part by the U.S. National Science Foundation under Grant CCF-2153371. The authors are with the Department of Mathematical and Statistical Sciences, Marquette University, Milwaukee, WI, USA. (Corresponding author: Gregory Ongie, gregory.ongie@marquette.edu.)}}

\makeatletter
\def\ps@arxivtitle{\def\@oddhead{\hbox{}\scriptsize This work has been submitted to the IEEE for possible publication. Copyright may be transferred without notice, after which this version may no longer be accessible.\hfil\thepage}\let\@evenhead\@oddhead\let\@oddfoot\@empty\let\@evenfoot\@empty}
\makeatother
\begin{document}
\maketitle
\thispagestyle{arxivtitle}

\begin{abstract}
Implicit neural representations (INRs) are neural networks that encode images as functions mapping coordinates to image values. They have become popular for many CT reconstruction problems since they are fully differentiable and offer implicit regularization. INR training usually relies on ray tracing, which simulates projections by sampling the INR along random minibatches of rays. However, this approach requires a separable loss, such as least squares, which inherits the poor conditioning of the CT system and slows convergence. An alternative is to sample the INR on a grid and apply a voxel-based projector, which allows losses that act on complete projections, such as a filtered least squares (FLS) loss, with better conditioning. However, for 3D cone-beam CT, this alternative is limited by GPU memory, because direct auto-differentiation maintains the network's computational graph at every voxel. We propose two approaches for fast and memory-efficient INR training with a voxel-based projector. The first is a stochastic gradient approximation that differentiates through the INR only on a random minibatch of voxels. The second is an alternating direction method of multipliers (ADMM) formulation that alternates between CT data fitting in voxel space and INR fitting in coordinate space. We compare both approaches with ray tracing on real sparse-view cone-beam data across four INR architectures. ADMM with the FLS loss reaches the error level of ray tracing several times sooner for every architecture, including when ray tracing uses comparable peak GPU memory. The stochastic gradient approach uses less memory than ADMM but converges more slowly.
\end{abstract}


\section{Introduction}
Implicit neural representations (INRs) have recently gained popularity for computed tomography (CT) reconstruction, particularly from sparse-view or limited-angle data \cite{sun2021coil,zang2021intratomo,shen2022nerp,zha2022naf,fang2022snaf,song2023piner,wu2023scope,cai2024saxnerf,lee2024iterative}. Instead of representing an image or volume by pixels or voxels, an INR is a neural network $f_\theta:\R^d\rightarrow \R$ (with $d=2,3$) that takes a spatial coordinate as input and outputs the image value at that coordinate, which in CT is the attenuation value. Here $\theta\in\R^p$ denotes the trainable parameters of the INR. Often the number of parameters $p$ is much smaller than the number of pixels or voxels of a typical reconstruction volume, so an INR imparts an implicit regularization effect since it enforces compressibility of the representation. 

Despite its reliance on neural networks, INR-based CT reconstruction still has much in common with classical model-based iterative reconstruction (MBIR): given the measured projections, the INR parameters are fit by minimizing a data-fidelity loss between the measured data and the projections generated from the INR. Like other MBIR approaches, INR-based CT reconstruction is typically \emph{unsupervised}, in that it needs no ground-truth training images.

The projections of an INR are usually computed by evaluating the INR at sample points along each ray and integrating the values \cite{zha2022naf,fang2022snaf,fu2024attenuation,ruckert2022neat}, an approach adapted from neural radiance fields \cite{mildenhall2020nerf} that we call \emph{ray tracing}. A refinement of this model integrates the INR over the bundle of rays that reaches each detector element, with sample points placed adaptively along the bundle \cite{he2025raybundle}. Training proceeds on random minibatches of rays, and the memory of auto-differentiation grows with the number of rays per batch and the number of samples per ray, which limits the batch size. The ``attenuation field network'' of \cite{fu2024attenuation}, for example, needs about 20~GB of GPU memory for batches of 2048 rays with 512 samples per ray. Alternative specialized INR architectures for CT reconstruction with reduced memory demand have been proposed. Examples include the ``neural attenuation fields'' of \cite{zha2022naf}, which use a multiresolution hash encoding layer \cite{muller2022instant} followed by a small multilayer perceptron (MLP), and the ``neural adaptive tomography'' of \cite{ruckert2022neat}, which concentrates the samples in an adaptive octree representation. These approaches lower the cost of each update, but each update still sees only the rays of one batch, so training can require many updates.

Ray tracing also restricts the choice of data-fidelity loss. Since the rays of a batch are sampled independently, the loss must be a sum of terms for individual rays, such as the least squares (LS) loss. However, the LS loss inherits the poor conditioning of the tomographic system. Projection followed by backprojection strongly attenuates high spatial frequencies, so gradient-based fitting recovers fine details slowly. In iterative reconstruction, this is commonly addressed by filtering the projections, similar to the ramp filtering in filtered backprojection (FBP), which acts as a preconditioner \cite{clinthorne1993preconditioning,wang2019fast}. The same preconditioning can be applied to INR training with a filtered least squares (FLS) loss, which includes the filter in the data-fidelity term. However, the filter acts on complete detector rows, so it cannot be applied to independently sampled rays.

An alternative to ray tracing is to rasterize the INR on the reconstruction grid and to apply a standard discrete cone-beam projector to the resulting volume. Every update then uses the complete projection data, and losses that act on complete projections, such as the FLS loss, can be used. This formulation also uses existing GPU projectors and backprojectors, including projectors that model the finite size of the voxels and detector pixels, such as the separable footprint projector \cite{long2010separable}. Since the scan geometry enters only through these operators, this formulation applies without change to any geometry that they support, whereas ray tracing generates the rays of each measurement itself, so its implementation has to be adapted to each new geometry. However, for 3D cone-beam CT, direct auto-differentiation of this formulation is impractical, because the backward pass needs the activations of the network at every voxel, so the memory grows with the number of voxels.

\begin{figure}[!t]
\centering
\includegraphics[width=\columnwidth]{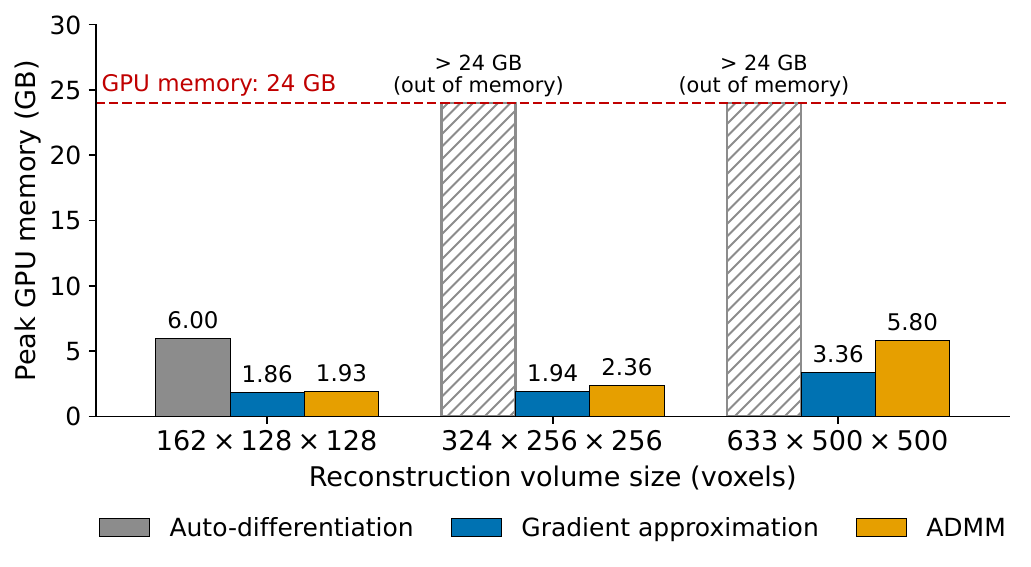}
\caption{\textbf{Memory of direct auto-differentiation compared with our proposed approaches.} Peak GPU memory (GB) for 3D INR reconstruction of the walnut dataset (120 views) using a hash-encoding architecture, for auto-differentiation, the proposed gradient approximation, and ADMM at three reconstruction volume sizes. Hatched bars marked $>24$ exceeded the 24 GB memory of the GPU.}
\label{fig:memory}
\end{figure}

This paper focuses on fast and memory-efficient training of INRs for 3D cone-beam CT with a voxel-based projector. We propose two approaches that keep the projector outside the neural-network computational graph. The first is a stochastic gradient approximation that expresses the gradient of the loss as a backprojected residual followed by a vector--Jacobian product with the INR, so that auto-differentiation is needed only for a minibatch of network evaluations. The second is an alternating direction method of multipliers (ADMM) formulation \cite{boyd2011distributed} that introduces an auxiliary voxel volume and alternates between a CT data-fitting update in voxel space, computed with projection and backprojection routines, and an INR-fitting update in coordinate space. The INR-fitting update needs no projections, so the network can be updated many times per call to the projector. Both approaches are formulated for a general differentiable data-fidelity loss, which includes the LS and FLS losses. Fig.~\ref{fig:memory} shows the peak GPU memory for three volume sizes, the largest being the $633\times500\times500$ walnut volume of our experiments: direct auto-differentiation exceeds the memory of a 24~GB GPU already at the middle size, whereas our two proposed approaches remain far below it even at the largest size.

This paper extends our recent conference papers \cite{najaf2025accelerated,najaf2026memory}. In \cite{najaf2025accelerated}, we proposed two ways to accelerate INR training, the FLS loss and an ADMM approach with the LS loss, and tested them on simulated 2D fan-beam data. In \cite{najaf2026memory}, we proposed the stochastic gradient approximation to reduce GPU memory, compared it with auto-differentiation on simulated 2D data, and applied it to real 3D cone-beam data. The new contributions of the present paper are the following.
\begin{itemize}
\item We extend the ADMM approach of \cite{najaf2025accelerated} to 3D cone-beam CT, with a minibatch INR-fitting step and a learning-rate schedule, and to a general data-fidelity loss.
\item We compare gradient approximation, ADMM, and ray tracing at a similar peak GPU memory, in terms of how fast the image error decreases during training and of its final value, on real sparse-view cone-beam data with four INR architectures. 
\item We give a reduced-memory implementation of ADMM that keeps one fewer volume-sized array on the GPU and scales to a $987\times934\times934$ volume on a single 24~GB GPU.
\item We study the effect of the minibatch size in the gradient approximation, and the convergence speed of ADMM and ray tracing as a function of the number of projection views.
\end{itemize}

The work most closely related to ours is ProxNF \cite{lozenski2024proxnf}, which trains neural fields for dynamic photoacoustic tomography. Like our ADMM approach, ProxNF evaluates the network on a voxel grid, applies the imaging operator outside the network's computational graph, and fits the network to voxel values without calling the operator. However, ProxNF uses a forward-backward splitting with a single gradient step on the data fit in each outer iteration, and its network represents the spatial dimensions by per-voxel coefficients, with a neural network only for the time dependence. In contrast, ADMM solves the data-fit subproblem with several CGLS iterations and updates a dual variable, and we fit coordinate-based INRs in all three spatial dimensions.

\section{Problem Formulation}\label{sec:formulation}

Let $\vy \in \R^m$ denote measured 3D cone-beam CT projection data, rearranged as a vector, and let $f_\theta:\R^3 \rightarrow \R$ be an INR with trainable parameters $\theta \in \R^p$ that is queried at spatial coordinates in the 3D field of view (FOV) and outputs attenuation values. Let $\gP$ denote a linear operator that approximates the line integrals of $f_\theta$ along the measured rays. INR-based CT reconstruction is typically posed as the optimization problem
\begin{equation}
\min_\theta \gL(\gP\{f_\theta\},\vy),
\label{eq:general_problem}
\end{equation}
where $\gL:\R^m\times\R^m\rightarrow\R$ is a loss function that is differentiable in its first argument.

With INRs, there is flexibility in how $\gP$ is implemented. Section~\ref{sec:raytracing} below describes a common ``ray tracing'' approach, which approximates line integrals by sampling the INR along each ray and serves as the baseline in our experiments. Our proposed approaches instead rasterize the INR on a regular voxel grid and apply a discrete projection operator. Let $\gE\{\cdot\}$ denote the evaluation operator that samples the INR at the $n$ voxel centers $\{\vr_i\}_{i=1}^n \subset \R^3$ within the reconstruction FOV, such that
\[
\gE\{f_\theta\} = \big(f_\theta(\vr_1),f_\theta(\vr_2),\ldots,f_\theta(\vr_n)\big)^\T \in \R^n,
\]
and let $\mP \in \R^{m\times n}$ denote a discrete cone-beam forward projection operator. Then $\gP\{f_\theta\} = \mP \gE\{f_\theta\}$, and \eqref{eq:general_problem} becomes
\begin{equation}
\min_\theta \gL(\mP \gE\{f_\theta\} ,\vy).
\label{eq:general2}
\end{equation}
Problem \eqref{eq:general2} is the central formulation of this paper. It views INR-based reconstruction as the estimation of a voxelized volume that is constrained to lie in the range of the evaluation map induced by the INR.

\subsection{Least Squares and Filtered Least Squares Losses}

We focus on two projection-domain losses. The first is the least squares loss
\begin{equation}
\gL_{\mathrm{LS}}(\vz,\vy)=\tfrac{1}{2}\norm{\vz-\vy}_2^2,
\label{eq:ls_loss}
\end{equation}
where $\vz=\mP\gE\{f_\theta\}$ denotes the predicted projections. The second is the filtered least squares (FLS) loss
\begin{equation}
\gL_{\mathrm{FLS}}(\vz,\vy)=\tfrac{1}{2}(\vz-\vy)^\T \mF (\vz-\vy),
\label{eq:fls_loss}
\end{equation}
where $\mF \in \R^{m\times m}$ is a symmetric positive semidefinite matrix that represents a filtering operation across detector coordinates, similar to the filtering stage of filtered backprojection (FBP). The filter used in our experiments is specified in Section~\ref{sec:setup}. The motivation for FLS is that the LS loss inherits the poor conditioning of the tomographic system. The filter acts as a preconditioner in the projection domain and improves the convergence of gradient-based INR fitting. Such filter-based preconditioning has a long history in iterative tomographic reconstruction \cite{clinthorne1993preconditioning,wang2019fast}. Since $\mF$ is symmetric positive semidefinite, \eqref{eq:fls_loss} equals $\frac{1}{2}\|\mF^{1/2}(\vz-\vy)\|_2^2$, so FLS is equivalent to a least squares loss weighted by $\mF$. Unlike a classical preconditioner, which changes the iterates but not the minimizer, this weighting can also change the minimizer when the data are noisy or inconsistent.

\subsection{\texorpdfstring{Memory Demands of Direct Auto-Differentiation}{Memory Demands of Direct Auto-Differentiation}}\label{sec:memory_issue}

A natural way to solve \eqref{eq:general2} is to minimize the loss with a gradient-based method, using auto-differentiation to compute the gradient with respect to $\theta$. We call this approach direct auto-differentiation. Each update evaluates the INR at all voxel centers, applies the projector, computes the loss, and differentiates through this computational graph. Auto-differentiation must retain the intermediate quantities of the forward pass until the backward pass is complete, including the activations of every network layer at every voxel. For the walnut volume of our experiments (Section~\ref{sec:data}), which has more than $10^{8}$ voxels inside the FOV, each neuron of the INR contributes $n$ stored activations, about half a gigabyte in single precision. Even a small INR with a few hundred neurons therefore needs far more memory than a single GPU can hold. This is the bottleneck seen in Fig.~\ref{fig:memory}. Gradient checkpointing \cite{chen2016training} reduces the memory of auto-differentiation by recomputing intermediate quantities during the backward pass instead of storing them. However, it still needs a backward pass through the network at all voxels in every update.
The two approaches proposed in Section~\ref{sec:methods} sidestep this issue by keeping the projector outside the computational graph and building this graph only for a minibatch of coordinates. They still need volume-sized arrays, but not the activations of the network at all voxels.

\subsection{Ray Tracing Baseline}\label{sec:raytracing}
A widely used alternative to the voxelized formulation \eqref{eq:general2} computes each projection value directly from the INR by sampling it along the corresponding ray \cite{zha2022naf,ruckert2022neat,fu2024attenuation}. We refer to this approach as \emph{ray tracing} and use it as the baseline in our experiments. Each measurement corresponds to the ray from the source to the center of a detector pixel. The INR is evaluated at a fixed number of equally spaced points on the part of this ray inside the FOV, and the line integral is approximated with the midpoint rule. In each iteration, a batch of rays is drawn at random, and the parameters are updated with the gradient of the mean squared error between the predicted and measured values of the batch, computed by auto-differentiation through all INR evaluations along these rays. The memory is therefore set by the number of rays per batch and the number of samples per ray. Since the rays are sampled independently, the loss must be separable over the rays, so we use ray tracing with the LS loss only. The FLS loss cannot be used, because its filter acts on complete detector rows.

Section~\ref{sec:methods} describes our two proposed approaches, which keep the voxelized formulation \eqref{eq:general2} and avoid the memory issue of Section~\ref{sec:memory_issue}.

\section{Proposed Approaches}\label{sec:methods}

\subsection{Stochastic Gradient Approximation}\label{sec:gradapprox}
Our first approach approximates the gradient of \eqref{eq:general2} without auto-differentiation through the projector. Define $\vz = \mP\gE\{f_\theta\}$, let $L(\theta)=\gL(\vz,\vy)$ denote the objective of \eqref{eq:general2} as a function of $\theta$, and let
\begin{equation}\label{eq:r_def}
\vg = \nabla_{\vz}\gL(\vz,\vy)
\end{equation}
be the gradient of the loss with respect to its first argument. For the LS loss, $\vg=\vz-\vy$ is the residual, and for the FLS loss, since $\mF$ is symmetric, $\vg=\mF(\vz-\vy)$ is the filtered residual. By the chain rule,
\begin{equation}\label{eq:chain_rule}
\nabla L(\theta)^\T = \vg^\T\frac{\partial \vz}{\partial \theta}
= \vg^\T\mP\left[\frac{\partial}{\partial\theta}\gE\{f_\theta\}\right],
\end{equation}
where $\frac{\partial}{\partial\theta}\gE\{f_\theta\}\in\R^{n\times p}$ is the Jacobian of the map $\theta\mapsto\gE\{f_\theta\}$, whose $i$th row is $\nabla_\theta f_\theta(\vr_i)^\T$. Defining the backprojected vector
\begin{equation}\label{eq:v_def}
\vv = \mP^\T\vg,
\end{equation}
the gradient becomes the vector--Jacobian product
\begin{equation}\label{eq:full_gradient}
\nabla L(\theta)
=\left[\frac{\partial}{\partial\theta}\gE\{f_\theta\}\right]^\T\vv
=\sum_{i=1}^{n}v_i\nabla_\theta f_\theta(\vr_i).
\end{equation}
In \eqref{eq:full_gradient}, the projector enters only through $\vv$, and the sum over voxels can be approximated from a random subset of them. Let $I$ be a random batch of indices drawn uniformly from $[n]=\{1,\ldots,n\}$, either as a subset of fixed size or independently with replacement. Then the stochastic gradient approximation
\begin{equation}\label{eq:grad_subsample}
\widehat{\nabla L}(\theta)=\frac{n}{|I|}\sum_{i\in I}v_i\nabla_\theta f_\theta(\vr_i)
\end{equation}
is unbiased, $\mathbb{E}_I[\widehat{\nabla L}(\theta)]=\nabla L(\theta)$. Its variance depends on the minibatch size and on the spatial variation of $v_i\nabla_\theta f_\theta(\vr_i)$. The effect of the minibatch size on reconstruction quality is studied empirically in Section~\ref{sec:usf_results}.

If $\vv$ is treated as a constant with respect to $\theta$, then \eqref{eq:grad_subsample} is the gradient of the virtual loss
\begin{equation}\label{eq:virtual_loss}
\widetilde{L}(\theta)=\frac{n}{|I|}\sum_{i\in I}v_i f_\theta(\vr_i),
\end{equation}
which is formed in every iteration with the current $\vv$ and a new batch $I$. We apply standard auto-differentiation to \eqref{eq:virtual_loss}, but only for the INR evaluated on the coordinate minibatch. Algorithm~\ref{alg:gradapprox} summarizes this approach. Its gradient estimate can be used in any first-order optimizer.

\begin{algorithm}[t]
\caption{Stochastic gradient approximation for INR-based CT reconstruction}
\label{alg:gradapprox}
\begin{algorithmic}[1]
\REQUIRE INR parameters $\theta$, measurements $\vy$
\STATE Evaluate $\vz=\mP\gE\{f_\theta\}$ without gradient tracking
\STATE Compute $\vg=\nabla_{\vz}\gL(\vz,\vy)$ without gradient tracking
\STATE Compute $\vv=\mP^\T\vg$ without gradient tracking
\STATE Sample random index set $I$ from $[n]$, $|I|\ll n$
\STATE Form $\widetilde{L}=\frac{n}{|I|}\sum_{i\in I}v_i f_\theta(\vr_i)$
\STATE \textbf{return} $\nabla_\theta\widetilde{L}$ by auto-differentiation through the INR only
\end{algorithmic}
\end{algorithm}

Apart from one volume-sized array and the projection data, the peak GPU memory of this approach is controlled by the minibatch size, since the neural-network graph is built only for the coordinate minibatch, and the INR is evaluated on the full grid in chunks of $|I|$ coordinates without gradient tracking. The exact gradient \eqref{eq:full_gradient} can be computed with the same memory by accumulating the gradients of partial sums over consecutive minibatches that cover all $n$ voxels. This needs $n/|I|$ backward passes per update and is used as a reference in Section~\ref{sec:usf_results}. Every iteration of Algorithm~\ref{alg:gradapprox} also needs one evaluation of the INR at all $n$ voxels without gradient tracking, one forward projection, and one backprojection, which sets its cost per update. This cost does not decrease with the minibatch size, which motivates the ADMM approach of Section~\ref{sec:admm}, where many INR updates share each projection.

\subsection{ADMM Approach}\label{sec:admm}
Our second approach introduces an auxiliary voxel volume $\vx\in\R^n$ and enforces the constraint that this volume equals the INR evaluated on the voxel grid. We solve this constrained problem with the alternating direction method of multipliers (ADMM) \cite{boyd2011distributed}. In iterative CT reconstruction, ADMM and related augmented Lagrangian methods introduce auxiliary variables that separate the data fit from the regularizer, so that each subproblem is simpler to solve \cite{ramani2012splitting,nien2015fast}. In our case, the auxiliary volume separates the CT data fit from the fitting of the INR. The constrained form of \eqref{eq:general2} is
\begin{equation}\label{eq:constrained_problem}
\min_{\vx,\theta} \gL(\mP\vx,\vy) \quad \text{s.t.}\quad \vx=\gE\{f_\theta\}.
\end{equation}
With a penalty parameter $\mu>0$ and the (scaled) dual variable $\vu\in\R^n$, the (scaled) augmented Lagrangian is, up to a term that depends only on $\vu$, given by 
\begin{equation}\label{eq:aug_lag}
\mathsf{AL}(\vx,\theta,\vu) = \gL(\mP\vx,\vy)+\frac{\mu}{2}\|\vx-\gE\{f_\theta\}+\vu\|_2^2.
\end{equation}
ADMM minimizes $\mathsf{AL}$ alternately over $\vx$ and over $\theta$ with the other variables held fixed, and then updates the dual variable $\vu$. We initialize the INR parameters to $\theta_0$ and set $\vx_0=\vq_0=\vu_0=\mathbf{0}$. Dropping the terms that do not depend on the variable being minimized, the ADMM updates for $k=0,1,2,\ldots$ are
\begin{align}
\vx_{k+1} &= \argmin_{\vx}\; \gL(\mP\vx,\vy)
+\frac{\mu}{2}\|\vx-(\vq_k-\vu_k)\|_2^2, \label{eq:admm_x}\\
\theta_{k+1} &= \argmin_{\theta}\; \|\gE\{f_\theta\}-(\vx_{k+1}+\vu_k)\|_2^2, \label{eq:admm_theta}\\
\vq_{k+1} &= \gE\{f_{\theta_{k+1}}\}, \label{eq:admm_q}\\
\vu_{k+1} &= \vu_k+\vx_{k+1}-\vq_{k+1}. \label{eq:admm_u}
\end{align}
The $\vx$-update \eqref{eq:admm_x} is a CT data fit in voxel space that keeps $\vx$ close to $\vq_k-\vu_k$, the current INR output corrected by the dual variable. The $\theta$-update \eqref{eq:admm_theta} fits the INR to the voxel values of $\vx_{k+1}+\vu_k$. The INR is then evaluated on the voxel grid to give $\vq_{k+1}$ in \eqref{eq:admm_q}, and the dual update \eqref{eq:admm_u} adds the remaining mismatch $\vx_{k+1}-\vq_{k+1}$ to $\vu_k$. We assume that $\gL$ is convex in its first argument, as is the case for LS and FLS. The $\vx$-update \eqref{eq:admm_x} is then strongly convex with a unique solution. The $\theta$-update \eqref{eq:admm_theta} is a nonconvex INR fitting problem on the voxel grid. Exact solutions of both subproblems are expensive at this scale, so both are solved inexactly, as described next.

For the LS loss, the $\vx$-update \eqref{eq:admm_x} is the regularized least squares problem
\begin{equation}\label{eq:admm_ls_normal}
\min_{\vx}\ \tfrac12\|\mP\vx-\vy\|_2^2+\tfrac{\mu}{2}\|\vx-(\vq_k-\vu_k)\|_2^2,
\end{equation}
and for the FLS loss it is the weighted problem
\begin{equation}\label{eq:admm_fls_normal}
\min_{\vx}\ \tfrac12\|\mF^{1/2}(\mP\vx-\vy)\|_2^2+\tfrac{\mu}{2}\|\vx-(\vq_k-\vu_k)\|_2^2.
\end{equation}
We solve both approximately with the conjugate gradient least squares (CGLS) algorithm \cite{paige1982lsqr}, without preconditioner or constraint, with the forward and backprojections computed without gradient tracking. We run a fixed number $J$ of CGLS iterations, warm started from $\vx_k$, which costs $J+1$ forward projections and $J+1$ backprojections (and, for FLS, $J+1$ filterings of the projections).

With the target volume $\vt_k=\vx_{k+1}+\vu_k$ fixed, the $\theta$-update \eqref{eq:admm_theta} is the standard problem of fitting an INR to a given image or volume, which is usually solved with random minibatches of coordinates (see, e.g., \cite{muller2022instant}). Its objective $\sum_{i=1}^{n}\big(f_\theta(\vr_i)-t_{k,i}\big)^2$ is a sum over voxels, and, as in Section~\ref{sec:gradapprox}, we approximate it with minibatches of voxel indices drawn uniformly at random from $[n]$. We run a fixed number of Adam \cite{kingma2015adam} iterations, started from $\theta_k$, and each iteration takes one step on the minibatch loss
\begin{equation}\label{eq:admm_minibatch}
\frac{1}{|I|}\sum_{i\in I}\big(f_\theta(\vr_i)-t_{k,i}\big)^2
\end{equation}
for a new random batch $I$. Auto-differentiation is applied only to the $|I|$ INR evaluations of the batch, so the memory of the $\theta$-update is set by the minibatch size. We keep the state of Adam from one outer iteration to the next and decrease its learning rate log-linearly after every Adam step. The schedule we used is given in Appendix~\ref{app:settings}.  The decreasing learning rate reduces the effect of the minibatch noise. In our experiments, a constant learning rate over many ADMM outer iterations led to unstable training.

Since the constraint $\vx=\gE\{f_\theta\}$ is nonlinear, the standard convergence theory of ADMM does not apply, and ADMM is not guaranteed to converge to a solution of \eqref{eq:constrained_problem}. However, the decreasing learning rate we use effectively forces the iterates to converge: once the INR parameters stop changing between outer iterations, the dual update \eqref{eq:admm_u} drives the primal residual $\vx_k-\vq_k$ toward zero. The primal and dual residuals can be used to monitor progress \cite{boyd2011distributed,wang2021nonconvex}. We stop when the primal residual falls below a tolerance, or after a set maximum number of outer iterations.

ADMM uses three volume-sized variables, $\vx$, $\vq$, and $\vu$, and CGLS uses two more volume-sized work arrays, so ADMM requires storing five volume-sized arrays in total, plus additional projection-sized arrays for the measurements and the CGLS iterations. It therefore uses more memory than the gradient approximation, which needs one volume-sized array. In return, the ADMM $\theta$-update needs no projections, so the INR can be updated many times per call to the projector. The INR is also evaluated on the full grid only once per outer iteration, to form $\vq_{k+1}$, while the gradient approximation evaluates it on the full grid at every update. Algorithm~\ref{alg:admm} summarizes this approach. Algorithm~\ref{alg:admm_impl} in Appendix~\ref{app:admm} gives a detailed implementation, with a full accounting of the GPU memory buffers it requires. We include a reduced-memory option, which needs one fewer volume-sized GPU buffer at the cost of copying one volume to the CPU and back in each outer iteration. We use it only when GPU memory is the limiting factor, since the standard implementation is faster.

\begin{algorithm}[t]
\caption{ADMM for INR-based CT reconstruction}
\label{alg:admm}
\begin{algorithmic}[1]
\REQUIRE Measurements $\vy$, penalty parameter $\mu$, maximum number of outer iterations $K$, tolerance $\epsilon$
\STATE Initialize INR parameters $\theta$, $\vx\gets\mathbf{0}$, $\vq\gets\mathbf{0}$, $\vu\gets\mathbf{0}$
\FOR{$K$ iterations}
\STATE $\vx\gets \argmin_{\vx}\gL(\mP\vx,\vy)+\frac{\mu}{2}\|\vx-(\vq-\vu)\|_2^2$
\STATE $\theta\gets \argmin_{\theta}\|\gE\{f_\theta\}-(\vx+\vu)\|_2^2$
\STATE $\vq\gets\gE\{f_\theta\}$
\STATE $\vu\gets\vu+\vx-\vq$
\STATE Stop if $\vx-\vq$ is below the tolerance $\epsilon$
\ENDFOR
\STATE \textbf{return} $\theta$
\end{algorithmic}
\vspace{2pt}
{\footnotesize Note: In practice, we solve lines 3 and 4 only approximately. Algorithm~\ref{alg:admm_impl} in Appendix~\ref{app:admm} gives the implementation used in our experiments, with a full accounting of the GPU memory buffers it requires.}
\end{algorithm}

\section{Experiments}\label{sec:setup}
The experiments compare five approaches for sparse-view 3D cone-beam CT reconstruction: ray tracing (Section~\ref{sec:raytracing}), gradient approximation with the least squares and filtered least squares losses (GradApprox-LS and GradApprox-FLS), and ADMM with the least squares and filtered least squares losses (ADMM-LS and ADMM-FLS). The code for our experiments is publicly available.\footnote{\url{https://github.com/gregongie/fast-inr-ct-recon}} All voxel-based CT operations use the LivermorE AI Projector for Computed Tomography (LEAP) software package\footnote{\url{https://github.com/llnl/LEAP}} \cite{kim2023differentiable}: GPU forward projection, backprojection, projection filtering, and FBP reconstruction (the Feldkamp--Davis--Kress (FDK) algorithm \cite{feldkamp1984practical} for cone-beam data). Its matched projector and backprojector model the finite size of the voxels and detector pixels, similar to separable footprints \cite{long2010separable}. The ray tracing projector is our own PyTorch implementation, which takes the scan geometry from LEAP and evaluates the INR at the sample points of a batch of rays with auto-differentiation. The filter $\mF$ in the FLS loss is the projection filtering of the FDK implementation of LEAP, a Shepp--Logan ramp filter along the detector rows between two cosine weightings. It is symmetric positive semidefinite, and $\mP^\T\mF$ approximates an FBP reconstruction operator. All experiments were run on a single NVIDIA GeForce RTX 4090 GPU with 24~GB of memory.

\subsection{Datasets}\label{sec:data}

The main experiments use the cone-beam micro-CT scan of Walnut~1 of the dataset of \cite{der2019cone}, from the circular orbit with the source at the middle of its three heights. The scan contains 1201 projections over $360^\circ$ (the last repeats the first) on a $972\times768$ detector with 0.1496~mm pixels, source-to-object distance 66.01~mm, and source-to-detector distance 199.01~mm. The projections were dark- and flat-field corrected and converted to line integrals. We subsampled the 1200 distinct views by a factor of 10, giving 120 views with an angular spacing of $3^\circ$. The reconstruction volume was set to $633\times500\times500$ voxels of size $0.0762^3$~mm$^3$, and all INR reconstructions were restricted to the cylindrical FOV of the scanner, which contains $n\approx1.14\times10^{8}$ voxels. The sparse-view data consist of $m\approx9.0\times10^{7}$ measurements.

For a larger volume, we use the cone-beam micro-CT scan of a dried chicken leg bone acquired at the highest dose level of the dataset of \cite{meaney2022chicken}. The scan contains 361 projections over $360^\circ$ in steps of $1^\circ$ (the last repeats the first) on a $2368\times2240$ detector with 0.05~mm pixels, source-to-object distance 210.66~mm, and source-to-detector distance 553.74~mm. Each projection was shifted by four pixels to correct the center of rotation, downsampled by averaging over $2\times2$ pixels to $1184\times1120$ pixels of 0.1~mm, divided by the mean of a background patch, and converted to line integrals. We kept every 12th view, giving 30 views with a spacing of $12^\circ$. The reconstruction volume was set to $987\times934\times934$ voxels of size $0.0457^3$~mm$^3$ ($8.6\times10^{8}$ voxels, about 5.4 times the walnut volume), with $n\approx6.7\times10^{8}$ voxels inside the FOV. The sparse-view data consist of $m\approx4.0\times10^{7}$ measurements.

Since the true volumes are unknown, we use full-view reconstructions as references. For the references and the baselines, CGLS denotes 100 iterations of the preconditioned conjugate gradient solver of LEAP for the least squares problem with a nonnegativity constraint. This solver differs from the unpreconditioned, unconstrained CGLS used in the ADMM $\vx$-update. For the walnut dataset, the reference is a CGLS reconstruction from all 1200 views on the same grid. Sparse-view FBP, sparse-view CGLS, and a total variation (TV) regularized reconstruction serve as conventional baselines. The TV baseline minimizes $\|\mP\vx-\vy\|_2^2$ subject to $\mathrm{TV}(\vx)\le\tau$, where $\mathrm{TV}$ is the isotropic total variation. This was solved with 5000 iterations of a diagonally preconditioned primal--dual algorithm \cite{pock2011diagonal,sidky2012convex} using the same projector. We set $\tau$ to $\alpha$ times the TV of the reference volume and tuned $\alpha$ over the range $[0.5,1.5]$. The value $\alpha=0.6$ gave the lowest image MSE (Section~\ref{sec:eval}). For the chicken bone dataset, the reference is a CGLS reconstruction from all 360 views, and sparse-view CGLS is the baseline.

\subsection{INR Architectures and Training}\label{sec:training}
We use four INR architectures. Fourier feature networks (FFNs) \cite{tancik2020fourier} apply a random Fourier feature encoding to the input coordinates before an MLP with ReLU activation. SIREN \cite{sitzmann2020implicit} and WIRE \cite{saragadam2023wire} are MLPs with sinusoidal and Gabor wavelet activations, respectively. Hash encoding \cite{muller2022instant} combines a trainable multiresolution hash grid of features with a small MLP. Its efficient GPU implementation makes training fast, and it has been adopted for INR-based CT reconstruction, for example in NAF \cite{zha2022naf}. Each network maps coordinates in $[0,1]^3$ to a scalar attenuation value. All four architectures are used for the walnut dataset, and FFNs and hash encoding are used for the chicken bone dataset. For each architecture, all training approaches use the same network hyperparameters (depth, width, and encoding parameters) and the same initial weights. We tuned the training settings, such as the learning rate, the number of iterations, and the ADMM penalty parameter, separately for each architecture and approach, keeping those with the lowest final error with respect to the reference. All settings are listed in Tables~\ref{tab:hparams} and \ref{tab:hparams_chicken} in Appendix~\ref{app:settings}.

The gradient approximation and the $\theta$-update of ADMM use coordinate minibatches of size $\lfloor n/\mathrm{USF}\rfloor$, drawn uniformly with replacement, where $\mathrm{USF}$ is the undersampling factor. ADMM stops after the maximum number of outer iterations, or earlier when the mean square of the primal residual over the evaluation region (Section~\ref{sec:eval}) falls below $10^{-10}$. This tolerance ended three walnut runs early (FFNs with ADMM-LS, and hash encoding with ADMM-LS and ADMM-FLS). All approaches use the Adam optimizer. ADMM uses the log-linear learning-rate schedule of Section~\ref{sec:admm}, and ray tracing and the gradient approximation use a plateau schedule that halves the learning rate when the loss stops improving.

Ray tracing draws its rays uniformly at random with replacement, with the number of samples per ray set so that every ray is sampled at least once per voxel width inside the FOV. The GPU memory of ray tracing grows with the number of rays per batch, and we chose this number to give a peak GPU memory similar to that of our approaches. For hash encoding, 512 rays per batch use less memory than ADMM, so Section~\ref{sec:views_results} also compares ADMM-FLS with ray tracing at 4096 rays per batch, which makes the memory of ray tracing comparable to that of ADMM.

\begin{figure*}[!tp]
\centering
\includegraphics[width=\textwidth]{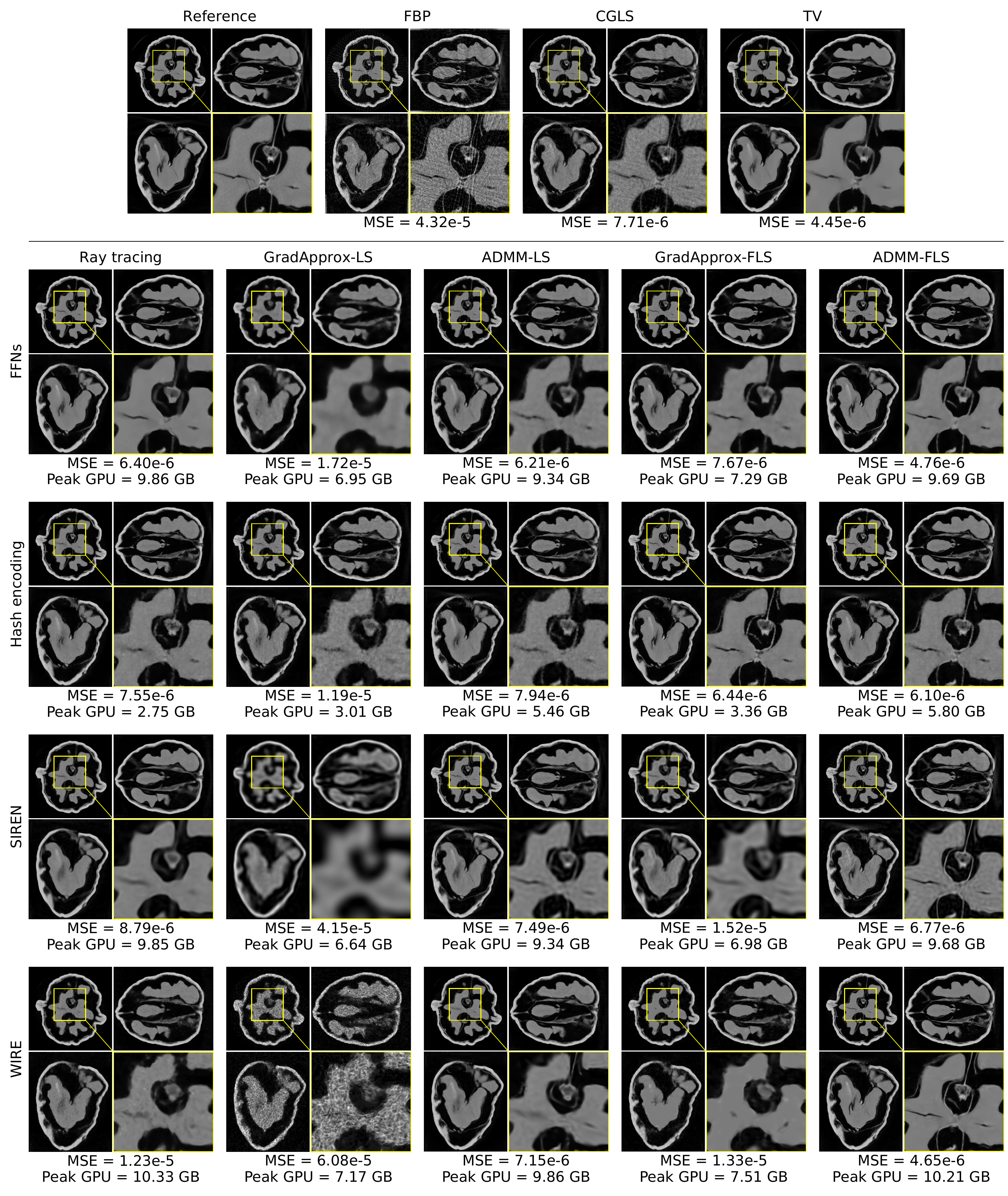}
\caption{\textbf{Main comparison: reconstruction quality of all approaches on the walnut dataset.} Reconstructions from 120 views. Top row: reference (CGLS from 1200 views), sparse-view FBP, CGLS, and TV. Lower rows: one row per architecture, with ray tracing (512 rays per iteration), GradApprox-LS, ADMM-LS, GradApprox-FLS, and ADMM-FLS in the columns. Each panel shows the final reconstruction as an axial slice with a zoomed region (yellow box), a sagittal slice (right), and a coronal slice (bottom), with the image MSE and, for the INR runs, the peak GPU memory. Intensity window $[0,0.08]~\mathrm{mm}^{-1}$.}
\label{fig:inr_reconstructions}
\end{figure*}

\begin{figure*}[!t]
\centering
\includegraphics[width=0.95\linewidth]{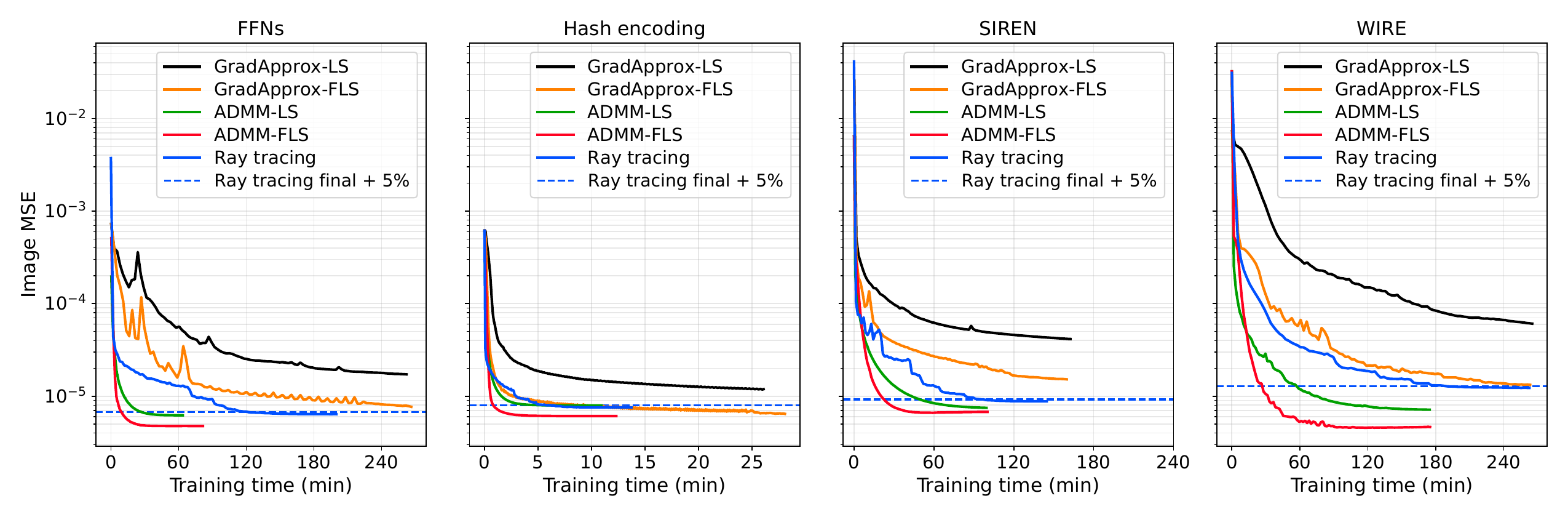}
\caption{\textbf{Main comparison: convergence speed of all approaches on the walnut dataset.} Image MSE as a function of training time for the walnut reconstructions of Fig.~\ref{fig:inr_reconstructions}. Note the different time axis for hash encoding. The dashed lines mark 5\% above the final image MSE of ray tracing.}
\label{fig:image_mse_plots}
\end{figure*}

\subsection{Evaluation}\label{sec:eval}
As our main image quality metric, we report the \emph{image MSE}, the mean squared error (MSE) of a voxelized reconstruction with respect to the reference volume, computed over an evaluation region $\Omega$ of voxels. The evaluation region excludes the axial slices at the ends of the volume, which are crossed by few rays in the cone-beam geometry. Artifacts in these slices would otherwise dominate the image MSE, and excluding them makes this metric agree more closely with the visual comparison of the reconstructions. For the walnut dataset, $\Omega$ is a cylinder whose radius is 20 voxels less than half the volume width, without 50 axial slices at each end of the volume. The reduced radius also excludes edge artifacts near the boundary of the FOV, and the region contains $8.9\times10^{7}$ voxels. For the chicken bone dataset, $\Omega$ is the full FOV cylinder without the lowest 240 and the highest 37 axial slices. The reconstruction is the INR evaluated on the voxel grid for ray tracing and the gradient approximation, and the INR output $\vq=\gE\{f_{\theta}\}$ for ADMM (not the auxiliary volume $\vx$). The image MSE was evaluated after every outer iteration of ADMM, every 10 iterations of the gradient approximation, and every 1000 iterations of ray tracing. The training time excludes these evaluations. Peak GPU memory is the maximum memory used by the process, as reported by \texttt{nvidia-smi} and sampled every 10~s.

\section{Results}\label{sec:results}

\begin{figure*}[!tp]
\centering
\begin{minipage}[c]{0.60\textwidth}
\centering
\includegraphics[width=\linewidth]{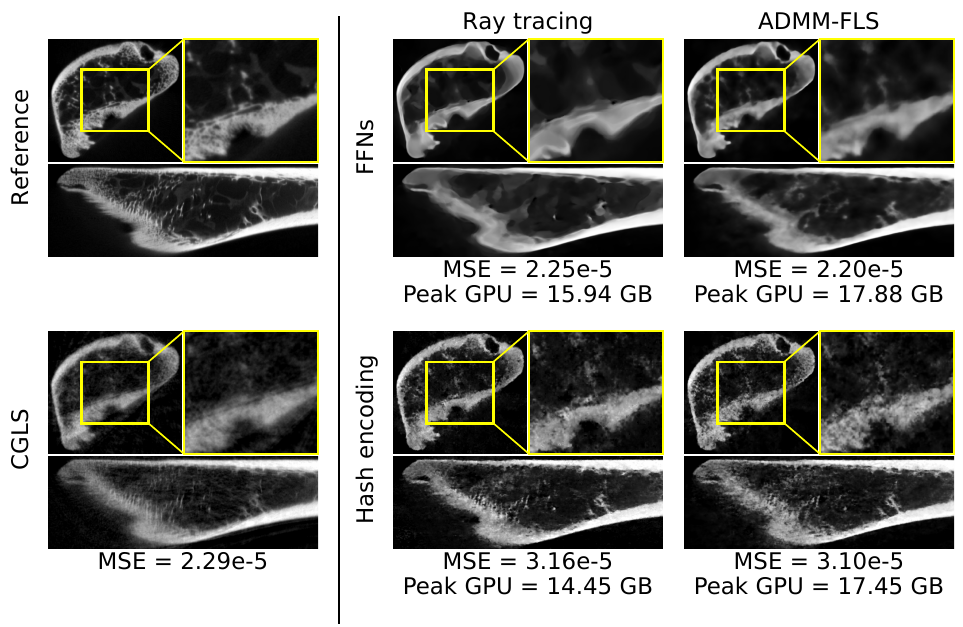}
\end{minipage}\hfill
\begin{minipage}[c]{0.38\textwidth}
\centering
\includegraphics[width=\linewidth]{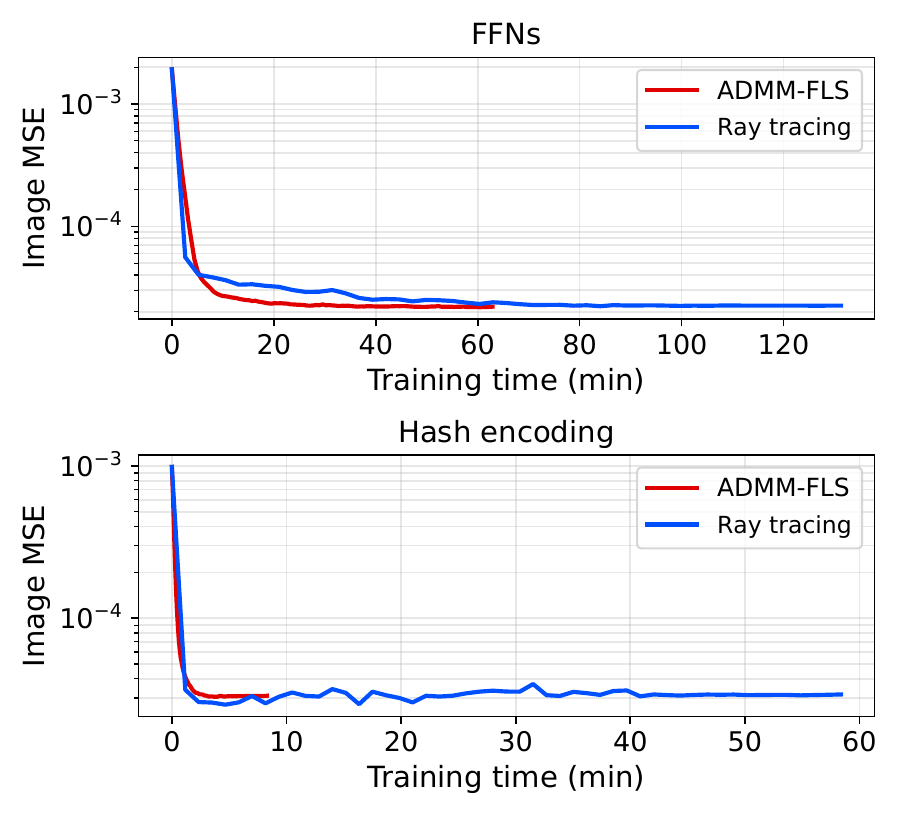}
\end{minipage}
\caption{\textbf{Reconstruction of a large-scale volume.} Chicken bone ($987\times934\times934$ voxels) reconstructed from 30 projections of $1184\times1120$ pixels. Left: reference (CGLS from 360 views), sparse-view CGLS, and INR reconstructions with ray tracing (1024 rays per iteration for FFNs and 6144 for hash encoding) and ADMM-FLS for FFNs and hash encoding. Each panel shows an axial slice with a zoomed region (yellow box) and a coronal slice, with the image MSE and, for the INR runs, the peak GPU memory. The slices are heavily cropped, since the bone occupies only a small part of the reconstruction volume. Right: image MSE as a function of training time for the same four runs.}
\label{fig:chicken}
\end{figure*}

\begin{figure*}[!t]
\centering
\includegraphics[width=0.9\linewidth]{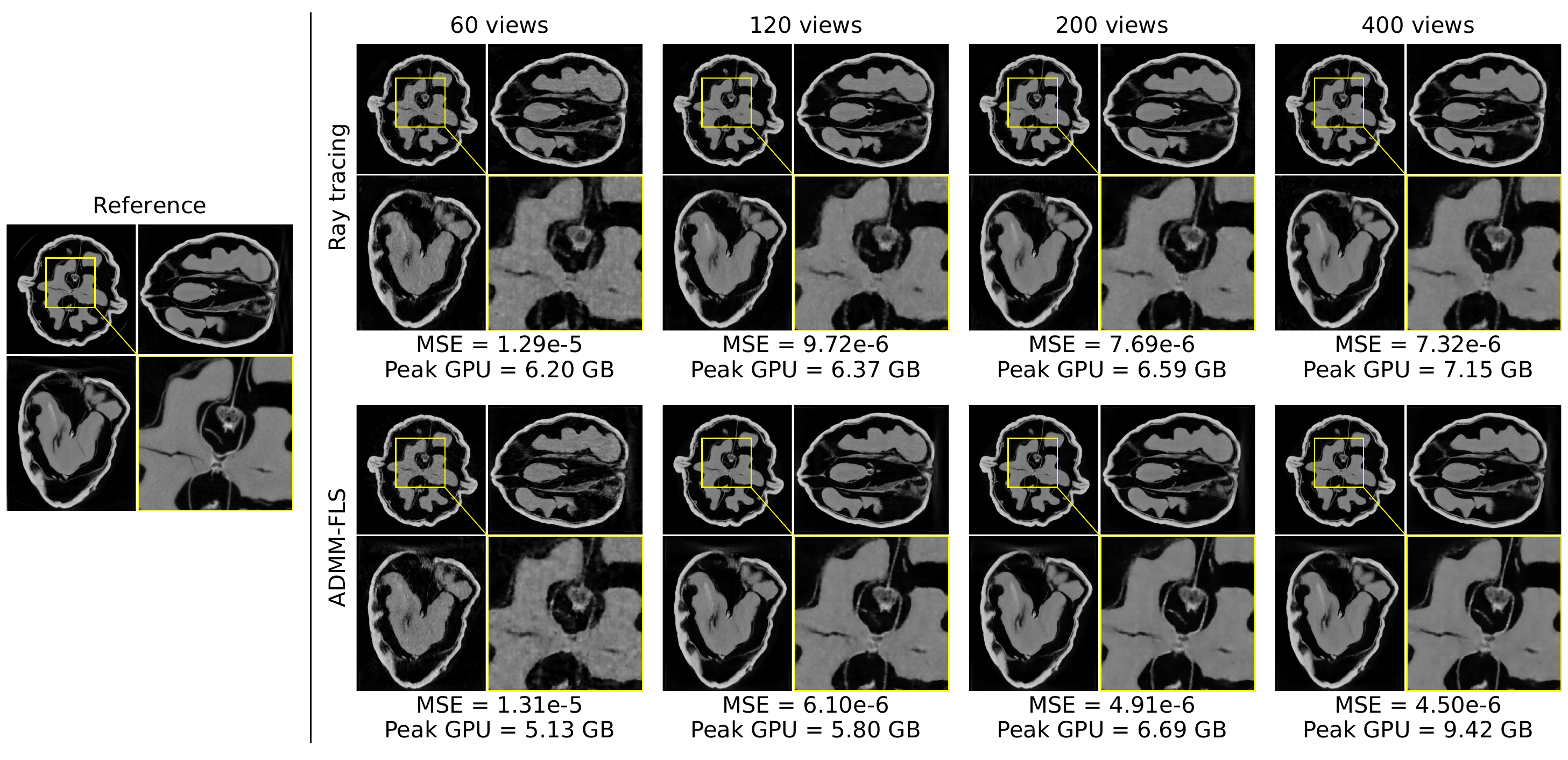}
\caption{\textbf{Effect of the number of views: reconstruction quality.} Left: reference (CGLS from 1200 views). Right: reconstructions of the walnut for 60 to 400 views with hash encoding: ray tracing with 4096 rays per iteration (top) and ADMM-FLS (bottom). Each panel shows an axial slice with a zoomed region (yellow box) and two orthogonal slices, with the image MSE and the peak GPU memory of the run.}
\label{fig:views_recon}
\end{figure*}

\begin{figure}[!t]
\centering
\includegraphics[width=\columnwidth]{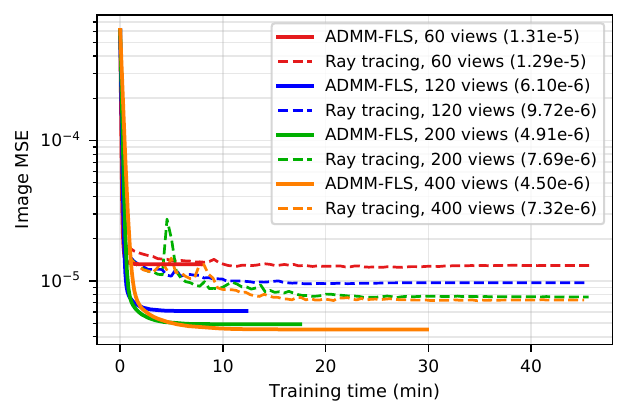}
\caption{\textbf{Effect of the number of views on convergence speed.} Image MSE as a function of training time for 60, 120, 200, and 400 views (hash encoding, with ADMM-FLS solid and ray tracing dashed). The final image MSE of each run is given in the legend. Ray tracing uses 4096 rays per iteration here, which makes its peak GPU memory comparable to that of ADMM-FLS.}
\label{fig:views}
\end{figure}

\begin{figure*}[!tp]
\centering
\includegraphics[width=\linewidth]{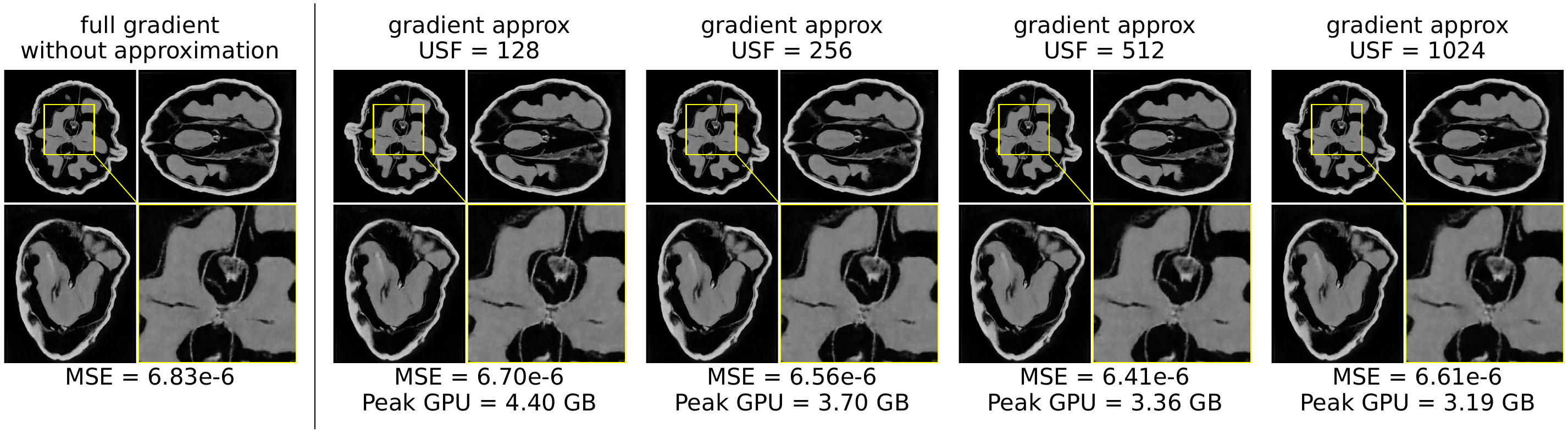}
\caption{\textbf{Reconstruction quality of the gradient approximation for different minibatch sizes.} Gradient approximation with hash encoding and the FLS loss for four undersampling factors (USF, with minibatches of $\lfloor n/\mathrm{USF}\rfloor$ coordinates), compared with the full gradient. For each USF, the trial with the median final MSE among five trials is shown. Each panel shows the final reconstruction as an axial slice with a zoomed region (yellow box), a sagittal slice (right), and a coronal slice (bottom), with the image MSE and, for the gradient approximation runs, the peak GPU memory. Intensity window $[0,0.08]~\mathrm{mm}^{-1}$.}
\label{fig:usf}
\end{figure*}

\subsection{Main Comparison: Convergence Speed and Image Quality}\label{sec:walnut_results}

Fig.~\ref{fig:inr_reconstructions} shows the final reconstructions of the walnut dataset from 120 views and their image MSE. With one exception, all INR approaches reach an image MSE well below that of sparse-view FBP. The exception is the gradient approximation with the LS loss. It has the highest image MSE for every architecture, and its SIREN and WIRE runs end at about the image MSE of FBP or above. As the zoomed regions show, its reconstructions have not yet recovered the fine structures of the walnut at the end of its run. For both the gradient approximation and ADMM, the FLS loss gives a lower final image MSE than the LS loss for every architecture. Ray tracing ends below the image MSE of sparse-view CGLS for FFNs and hash encoding, but above it for SIREN and WIRE. Among the INR approaches, ADMM-FLS gives the lowest final image MSE for every architecture, below that of CGLS for all four architectures. We note that TV gives the lowest image MSE of all methods ($4.45$$\times$$10^{-6}$). However, ADMM-FLS with WIRE and FFNs achieve comparable image MSEs ($4.65$$\times$$10^{-6}$ and $4.76$$\times$$10^{-6}$, respectively). Additionally, we observe some qualitative differences between these reconstructions. In the zoomed regions, the TV reconstruction has flatter homogeneous regions, whereas thin filament-like structures appear with lower contrast than in these ADMM-FLS reconstructions, most clearly for WIRE.

The curves in Fig.~\ref{fig:image_mse_plots} show large differences in how fast the image MSE decreases versus wall clock time. For all four architectures, the image MSE of ADMM-FLS falls below the final image MSE of ray tracing long before ray tracing reaches it and stays below it for the rest of the run. To quantify this, we record the training time at which an approach first reaches an image MSE at most 5\% above the final image MSE of ray tracing (dashed lines in Fig.~\ref{fig:image_mse_plots}). This tolerance is just above the run-to-run variation of a few percent (Section~\ref{sec:usf_results}). ADMM-FLS reaches this level roughly 4 to 13 times sooner than ray tracing for all four architectures. ADMM-LS reaches it roughly 2 to 4.5 times sooner than ray tracing for FFNs, SIREN, and WIRE, but ends slightly above it for hash encoding. Within its iteration budget, the gradient approximation reaches this level only for hash encoding with the FLS loss, and later than ray tracing.

Fig.~\ref{fig:inr_reconstructions} also gives the peak GPU memory of each run. For each architecture, the gradient approximation uses less memory than ADMM. For hash encoding, ray tracing with 512 rays per iteration uses less memory than ADMM, so Section~\ref{sec:views_results} also compares ADMM-FLS and ray tracing at comparable memory.

\subsection{Scalability to a Large Volume}\label{sec:chicken_results}

To test whether ADMM scales to large volumes, we reconstruct the chicken bone dataset, whose $987\times934\times934$ grid has about 5.4 times as many voxels as the walnut volume. Fig.~\ref{fig:chicken} compares ADMM-FLS, using the reduced-memory implementation of Appendix~\ref{app:admm}, with ray tracing for FFNs and hash encoding. We do not run our other proposed approach, the gradient approximation (GradApprox-LS and GradApprox-FLS), on this dataset. Although it needs fewer volume-sized arrays than ADMM, it converged much more slowly than ADMM and ray tracing on the walnut dataset (Section~\ref{sec:walnut_results}). 

At this size, each volume-sized array takes 3.2~GB, and these arrays account for most of the memory of ADMM. ADMM-FLS and ray tracing nevertheless both fit on the 24~GB GPU, whereas direct auto-differentiation already exceeds this memory at the smaller walnut volume (Fig.~\ref{fig:memory}). ADMM-FLS peaks at about 18~GB, and ray tracing with 1024 (FFNs) or 6144 (hash encoding) rays per iteration uses 2 to 3~GB less. With only 30 views, all INR runs and sparse-view CGLS end at image MSEs of the same order, and all show the effect of the angular undersampling. For FFNs, ADMM-FLS and ray tracing both end at about the image MSE of CGLS, and for hash encoding both end above it. ADMM-FLS reaches its final level in about a third of the time ray tracing needs for FFNs, whereas for hash encoding both approaches reach their final levels within the first few minutes.

\subsection{Robustness to the Number of Views}\label{sec:views_results}

To check that the results of Section~\ref{sec:walnut_results} are not specific to 120 views, we compare ADMM-FLS and ray tracing on the walnut dataset with 60, 120, 200, and 400 views, obtained by keeping every 20th, 10th, 6th, or 3rd view of the full scan. This experiment uses a hash encoding INR, and ray tracing uses 4096 rays per iteration, which makes its peak memory comparable to that of ADMM. Figs.~\ref{fig:views_recon} and \ref{fig:views} show the reconstructions and the image MSE as a function of training time. For every number of views, the image MSE of ADMM-FLS reaches its final level within the first few minutes, whereas ray tracing needs considerably longer to reach its final level. For 120 views and more, ADMM-FLS also ends at a lower image MSE than ray tracing, and for 60 views the two end at about the same image MSE. The benefits of ADMM-FLS seen with 120 views therefore hold across this range of views. Larger batches also did not improve ray tracing. With 4096 rays per iteration, the 120-view ray tracing run ends at a higher image MSE than the 512-ray run of Fig.~\ref{fig:inr_reconstructions}, although it processes four times as many rays in total.

\subsection{Minibatch Size in the Gradient Approximation}\label{sec:usf_results}

The gradient approximation of Section~\ref{sec:gradapprox} is unbiased, but its variance grows as the minibatch shrinks. To test whether this affects the reconstruction, we run GradApprox-FLS with hash encoding and the settings of Table~\ref{tab:hparams} on the walnut dataset for four undersampling factors, $\mathrm{USF}=128$, 256, 512, and 1024, and compare it with the full gradient (Fig.~\ref{fig:usf}). The full gradient is computed by accumulating the gradients of all 512 minibatches of $n/512$ coordinates before each update. It is the same gradient that direct auto-differentiation of \eqref{eq:general2} would compute, but it needs 512 backward passes per update instead of one. For all four undersampling factors, the final image MSE of the gradient approximation is within about 6\% of that of the full gradient, and it varies by only a few percent between five trials with different random minibatches. Reducing the minibatch from $n/128$ to $n/1024$ coordinates therefore does not degrade the reconstruction, while it lowers the peak memory from 4.4 to 3.2~GB. The gradient approximation thus reaches about the same image MSE as direct auto-differentiation would, which does not fit on the GPU at this volume size (Fig.~\ref{fig:memory}). 

\section{Discussion}\label{sec:discussion}

\subsection{Interpretation of the Results and Guide to Usage}\label{sec:disc_results}

In our experiments, ADMM generally converged fastest and the gradient approximation slowest, with ray tracing in between. This ordering follows from the cost of each parameter update and the amount of data it uses. Ray tracing is cheap per update, but each update uses only a small batch of rays and is limited to the LS loss. The gradient approximation uses all measurements in every update, but each update evaluates the INR on the full grid and calls the projector and backprojector, so it is the slowest of the three approaches per update, and its image MSE was still decreasing at the end of our runs. ADMM avoids both limitations: its INR-fitting step needs no projections, so each outer iteration combines one evaluation of the INR on the full grid and a few CGLS iterations with many parameter updates of the INR.

The FLS loss speeds up ADMM further. Since $\mP^\T\mF$ approximates an FBP operator, problem \eqref{eq:admm_fls_normal} is expected to be better conditioned than \eqref{eq:admm_ls_normal}, so the CGLS iterations in each outer iteration make more progress. For both the gradient approximation and ADMM, the FLS loss gave a lower final image MSE than the LS loss for every architecture, and ADMM-FLS generally gave the lowest image MSE among the INR approaches. 

Based on these results, we give the following recommendations: ADMM with the FLS loss is preferred when the volume-sized arrays fit on the GPU together with the work memory of the projector. The reduced-memory implementation of Appendix~\ref{app:admm} extends this to larger volumes, such as the chicken bone dataset, with a marginal increase in reconstruction time. The gradient approximation approach is a useful fallback when memory is the binding constraint or when a standard training loop must be kept. It needs only one volume-sized array, the memory of its network part is set by the minibatch size alone, it has no auxiliary variables or penalty parameter, and with the FLS loss its final image MSE was at or below that of CGLS for FFNs and hash encoding. However, ray tracing remains the only viable option when even one volume-sized array does not fit on the GPU.

\subsection{Limitations}\label{sec:disc_limits}

This study focused on two targets (micro-CT scans of a walnut and a chicken bone), a fixed set of architectures and training settings, and one run per configuration except in the minibatch-size study, so small differences between configurations should be interpreted with caution. The reference volumes are full-view CGLS reconstructions computed with the same voxel-based projector that our proposed approaches use. Ray tracing uses a different discretization of the forward model, so the reference may favor the voxel-based approaches to some extent. The training times reported depend on the implementation and the hardware. In particular, the voxel-based approaches use the optimized GPU projectors of LEAP, whereas our ray tracer is written in PyTorch, so a more optimized implementation of ray tracing could narrow the speed difference. We chose the training settings of all approaches with the help of the reference, which is not available in practice. Finally, ADMM has no convergence guarantee for this nonconvex problem, and its final image MSE, like that of the other approaches, depends on the learning-rate schedule and on the stopping criterion.

\subsection{Extensions}\label{sec:disc_ext}

Both of our proposed approaches access the forward model only through its forward and adjoint operators, outside the auto-differentiation graph, and are formulated for a general differentiable data-fidelity loss. Therefore, they are not specific to CT and could be used for other inverse problems in which an INR is fitted to measurements through a linear forward model. One example is accelerated MRI, where the forward model is based on the Fourier transform and acts on the whole image at once, so the INR has to be evaluated at all coordinates in every iteration, and the memory of auto-differentiation becomes a limitation for large volumes \cite{yu2026bilevel}. Another is dynamic CT \cite{reed2021dynamic}, where the object also changes with time. A third is PET, where INRs have recently been fitted directly to sinograms with a forward projection model and a loss adapted to PET data \cite{moussaoui2025implicit}. Our approaches also do not depend on the representation being a neural network. They only require a parametric model that can be evaluated at the voxel centers and differentiated with respect to its parameters on a minibatch of coordinates, such as 3D Gaussian representations \cite{li20253dgr,zha2024r2gaussian}.

Ordered subsets (OS) methods, which update the image using only a subset of the projection views at a time \cite{hudson1994accelerated}, are a standard way to accelerate iterative CT reconstruction, including momentum-based methods \cite{haase2020improved} and augmented Lagrangian methods \cite{nien2015fast}. Both of our approaches are compatible with OS. In the gradient approximation, the backprojected residual $\vv$ could be computed from a subset of the views in each iteration, which would reduce the cost of the projection and backprojection, though not of the full-grid evaluation of the INR. In ADMM, the CGLS solver of the $\vx$-update could be replaced by an OS-based solver such as that of \cite{nien2015fast}, which would reduce the number of full projections per outer iteration.

Several other works have investigated ways to accelerate or improve INR training in general settings by changing the network architecture, the optimizer, or the initialization. For example, batch normalization reduces the spread of the eigenvalues of the network's neural tangent kernel and thereby its spectral bias \cite{cai2024batch}. Alternative optimizers such as Muon, which produce high-rank, nearly orthogonal updates of the weight matrices, were shown to substantially improve the fidelity of INRs without changing the architecture \cite{mcginnis2026optimizing}. Pretraining techniques can also provide good initialization of the INR weights, for example by meta-learning on a class of signals \cite{tancik2021learned}, by fitting a prior image of the same subject \cite{shen2022nerp}, or by transferring a network trained on other CBCT scans \cite{xu2025nerf}. These strategies act on the INR-fitting step, which in both of our approaches is a standard training loop on coordinate minibatches, with the virtual loss \eqref{eq:virtual_loss} for the gradient approximation and the minibatch loss \eqref{eq:admm_minibatch} for the $\theta$-update of ADMM. Changes to the architecture, optimizer, or initialization are therefore complementary to our approaches and could be incorporated into this step without changing the rest of the algorithms. Similarly, the splitting of ADMM makes it straightforward to add an explicit regularizer in the voxel-space update.

\section{Conclusion}
We proposed two memory-efficient approaches for training INRs with a voxel-based cone-beam projector in 3D, where direct auto-differentiation exceeds the memory of a 24~GB GPU at typical volume sizes. The first is a stochastic gradient approximation that backpropagates only through a minibatch of coordinates, and the second is an ADMM formulation that separates the CT update from the INR update. In our main experiments on the walnut dataset with four INR architectures, ADMM with the FLS loss reached the final image MSE of ray tracing several times sooner for every architecture, including when ray tracing used comparable peak GPU memory. The gradient approximation used less memory than ADMM but converged more slowly. On the $987\times934\times934$ chicken bone volume, ADMM and ray tracing both trained on a single 24~GB GPU. Future work includes incorporating ordered subsets of the projection views \cite{hudson1994accelerated,nien2015fast} and applying our approaches to other inverse problems with linear forward models, such as PET and MRI.

\appendices
\section{Implementation of the ADMM Approach}\label{app:admm}
\begin{algorithm}[!b]
\caption{Practical implementation of Algorithm~\ref{alg:admm} with explicit memory buffers}
\label{alg:admm_impl}
\footnotesize
\begin{algorithmic}[1]
\REQUIRE measurements \texttt{y}, initial INR weights $\theta_0$, penalty parameter $\mu$, maximum number of outer iterations $K$, number of CGLS iterations $J$ and Adam iterations $N$ per outer iteration, minibatch size $|I|$, initial Adam learning rate $\eta_0$, decay factor $\gamma$ per outer iteration, convergence tolerance $\epsilon$, flag \textit{lowmem}
\item[] \textbf{Memory Buffers} (on the GPU unless noted):\\[1pt]
\begin{tabular}{@{\hspace{1em}}l@{\hspace{5pt}}l@{}}
\multicolumn{2}{@{\hspace{1em}}l}{\textit{Volume-sized:}}\\
\hspace{1em}\texttt{x}, \texttt{q}, \texttt{u} & ADMM variables\\
\hspace{1em}\texttt{p}, \texttt{s} & CGLS search direction and normal-equation residual\\
 & (if \textit{lowmem}, \texttt{s} and \texttt{u} share one GPU buffer)\\
\hspace{1em}\texttt{u\_cpu} & copy of \texttt{u} on the CPU (\textit{lowmem} only)\\
\multicolumn{2}{@{\hspace{1em}}l}{\textit{Projection-sized:}}\\
\hspace{1em}\texttt{y}, \texttt{r} & measurements and CGLS filtered data residual\\
\hspace{1em}\texttt{d}, \texttt{w} & CGLS auxiliary variables $\mP\texttt{p}$ and $\mF\texttt{d}$\\
 & (for LS loss, $\mF=\mI$, so \texttt{d} and \texttt{w} share one GPU buffer)\\
\multicolumn{2}{@{\hspace{1em}}l}{\textit{Network:} INR weights $\theta$ and the Adam state}
\end{tabular}
\STATE $\theta\gets\theta_0$;\ \texttt{x}, \texttt{q}, \texttt{u} $\gets\mathbf{0}$
\FOR{$k=0,1,\ldots,K-1$}
\item[] \textit{$\vx$-update \eqref{eq:admm_x}: run $J$ CGLS iterations started from $\vx_k$}
\STATE \texttt{q} $\gets$ \texttt{q} $-$ \texttt{u} \COMMENT{\texttt{q} $=\vq_k-\vu_k$}
\STATE \textbf{if} \textit{lowmem}: \texttt{u\_cpu} $\gets$ \texttt{u}
\STATE \texttt{r} $\gets\mF(\texttt{y}-\mP\,\texttt{x})$
\STATE \texttt{s} $\gets\mP^\T\texttt{r}+\mu(\texttt{q}-\texttt{x})$;\ \texttt{p} $\gets$ \texttt{s};\ $\rho\gets\|\texttt{s}\|^2$
\FOR{$j=1,\ldots,J$}
\STATE \texttt{d} $\gets\mP\,\texttt{p}$;\ \texttt{w} $\gets\mF\,\texttt{d}$
\STATE $\alpha\gets\rho/(\texttt{d}^\T\texttt{w}+\mu\|\texttt{p}\|^2)$
\STATE \texttt{x} $\gets$ \texttt{x} $+\,\alpha\,$\texttt{p};\ \texttt{r} $\gets$ \texttt{r} $-\,\alpha\,$\texttt{w}
\STATE \texttt{s} $\gets\mP^\T\texttt{r}+\mu(\texttt{q}-\texttt{x})$
\STATE \texttt{p} $\gets$ \texttt{s} $+\,(\|\texttt{s}\|^2/\rho)\,$\texttt{p};\ $\rho\gets\|\texttt{s}\|^2$
\ENDFOR \COMMENT{\texttt{x} $=\vx_{k+1}$}
\item[] \textit{$\theta$-update \eqref{eq:admm_theta}: run $N$ Adam steps started from $\theta_k$}
\STATE \textbf{if} \textit{lowmem}: \texttt{u} $\gets$ \texttt{u\_cpu}
\STATE \texttt{u} $\gets$ \texttt{u} $+$ \texttt{x} \COMMENT{\texttt{u} $=\vt_k$}
\FOR{$l=1,\ldots,N$}
\STATE set the Adam learning rate to $\eta_0\gamma^{k+(l-1)/N}$
\STATE $\theta\gets$ Adam step on \eqref{eq:admm_minibatch} for a random minibatch $I$
\ENDFOR \COMMENT{$\theta=\theta_{k+1}$}
\item[] \textit{$\vq$-update \eqref{eq:admm_q} and dual update \eqref{eq:admm_u}}
\STATE \texttt{q} $\gets\gE\{f_\theta\}$ \COMMENT{\texttt{q} $=\vq_{k+1}$}
\STATE \texttt{u} $\gets$ \texttt{u} $-$ \texttt{q} \COMMENT{\texttt{u} $=\vu_{k+1}$}
\STATE stop if the mean of $(\texttt{x}-\texttt{q})^2$ over $\Omega$ is $\le\epsilon$
\ENDFOR
\RETURN $\theta$
\end{algorithmic}
\end{algorithm}

Algorithm~\ref{alg:admm_impl} gives the practical implementation of Algorithm~\ref{alg:admm} used in our experiments, with all memory buffers specified. The flag \textit{lowmem} selects the reduced-memory implementation. Names in typewriter font denote buffers. Each buffer is allocated once, before the first outer iteration, and is updated in place, so the same buffer holds different iterates at different steps. The comments on the right state which iterate a buffer holds after that line. The operators $\mP$, $\mP^\T$, and $\mF$ are the forward projection, backprojection, and filtering routines of the projector. To form $\gE\{f_\theta\}$, the INR is evaluated on the $n$ voxels of the FOV in chunks of $|I|$ coordinates, without gradient tracking. The CGLS iterations approximately solve \eqref{eq:admm_ls_normal} for the LS loss or \eqref{eq:admm_fls_normal} for the FLS loss. The stopping rule uses the tolerance $\epsilon$ and the evaluation region $\Omega$ of Section~\ref{sec:eval}. 

The standard implementation keeps five volume-sized arrays on the GPU, namely \texttt{x}, \texttt{q}, \texttt{u}, \texttt{p}, and \texttt{s}. The reduced-memory implementation copies \texttt{u} to the CPU before the CGLS solve and uses its GPU buffer for \texttt{s}. It therefore needs four volume-sized arrays on the GPU, at the cost of copying one volume from the GPU to the CPU and back in every outer iteration. The projection-sized arrays are the same in both implementations. During each forward projection, the projector of LEAP also copies the volume into a GPU texture for hardware interpolation, as is common for GPU projectors, which temporarily adds one volume-sized array. At the peak, the standard implementation therefore holds six volume-sized arrays and the reduced-memory implementation five. We use the faster standard implementation whenever it fits in memory, as for the walnut dataset, where one volume-sized array takes 0.59~GB. For the chicken bone dataset, one volume-sized array takes 3.2~GB and the standard implementation exceeded the 24~GB memory of the GPU, so we use the reduced-memory implementation.

\section{Hyperparameter Settings}\label{app:settings}
\begin{table}[!t]
\centering
\caption{Network and Optimization Settings for the Walnut Experiments (120 Views)}
\label{tab:hparams}
\footnotesize
\setlength{\tabcolsep}{2.8pt}
\begin{tabular}{lcccc}
\toprule
\multicolumn{5}{c}{(a) Architecture, initial learning rate, and number of iterations}\\
\midrule
 & FFNs & Hash encoding & SIREN & WIRE\\
\midrule
Depth / width & 7 / 512 & 3 / 128 & 5 / 512 & 4 / 256\\
\midrule
\multicolumn{5}{l}{\emph{Ray tracing}}\\
Learning rate $\eta_0$ & $10^{-3}$ & $10^{-3}$ & $5\times10^{-5}$ & $10^{-4}$\\
Iterations & $100{,}000$ & $200{,}000$ & $100{,}000$ & $100{,}000$\\
\midrule
\multicolumn{5}{l}{\emph{GradApprox} (LS and FLS)}\\
Learning rate $\eta_0$ & $10^{-3}$ & $10^{-3}$ & $10^{-4}$ & $10^{-3}$\\
Iterations & $1{,}000$ & $3{,}000$ & $1{,}000$ & $1{,}000$\\
\midrule
\multicolumn{5}{l}{\emph{ADMM} (LS and FLS)}\\
Learning rate $\eta_0$ & $10^{-3}$ & $10^{-3}$ & $5\times10^{-5}$ & $5\times10^{-3}$\\
Iterations $N\times K$ & $100\times200$ & $100\times400$ & $1000\times100$ & $1000\times100$\\
\bottomrule
\end{tabular}

\vspace{6pt}
\begin{tabular}{lccc}
\toprule
\multicolumn{4}{c}{(b) Approach-specific optimization}\\
\midrule
Approach & Loss & Learning-rate schedule & $\mu$\\
\midrule
Ray tracing    & LS  & plateau    & --\\
GradApprox-LS  & LS  & plateau    & --\\
GradApprox-FLS & FLS & plateau    & --\\
ADMM-LS        & LS  & log-linear & $100$\\
ADMM-FLS       & FLS & log-linear & $3$\\
\bottomrule
\end{tabular}
\end{table}

Tables~\ref{tab:hparams} and \ref{tab:hparams_chicken} list the network and training hyperparameter settings used in all experiments. The depth is the total number of layers for SIREN and FFNs, and the number of hidden layers for hash encoding and WIRE. For the walnut dataset, FFNs use 512 frequencies with standard deviation 5. Hash encoding uses 16 levels with 2 features per level, a table size of $2^{14}$, and resolutions from 16 to 256. SIREN uses $\omega_0=30$, and WIRE uses $\omega_0=10$ and $s_0=10$. For the chicken bone dataset, FFNs use 128 frequencies with standard deviation 5, and hash encoding uses the walnut settings with resolutions from 16 to 512.

\begin{table}[!t]
\centering
\caption{Network and Optimization Settings for the Chicken Bone Experiments (30 Views)}
\label{tab:hparams_chicken}
\footnotesize
\setlength{\tabcolsep}{3.5pt}
\begin{tabular}{lcc}
\toprule
 & FFNs & Hash encoding\\
\midrule
Depth / width & 8 / 256 & 3 / 128\\
ReLU on INR output & no & yes\\
\midrule
\multicolumn{3}{l}{\emph{Ray tracing}}\\
Learning rate $\eta_0$ / iterations & $10^{-3}$ / $50{,}000$ & $10^{-3}$ / $50{,}000$\\
Rays per iteration & 1024 & {6144}\\
\midrule
\multicolumn{3}{l}{\emph{ADMM-FLS} (\textit{lowmem})}\\
Learning rate $\eta_0$ & $10^{-3}$ & $10^{-3}$\\
Iterations $N\times K$ & $100\times100$ & $100\times100$\\
Minibatch size $|I|$ & $\lfloor n/4096\rfloor$ & $\lfloor n/4096\rfloor$\\
$\mu$ / $J$ & 3 / 5 & 3 / 5\\
\bottomrule
\end{tabular}
\end{table}

In Table~\ref{tab:hparams}(a), $N\times K$ gives the number of Adam iterations per outer iteration and the maximum number of outer iterations of ADMM. The log-linear schedule of ADMM in Table~\ref{tab:hparams}(b) multiplies the learning rate by $\gamma^{1/N}$ after every Adam step, with $\gamma=10^{-1/50}$. The learning rate thus decreases by a factor of $\gamma$ per outer iteration and reaches one tenth of $\eta_0$ after 50 outer iterations. The plateau schedule of ray tracing and the gradient approximation starts at $\eta_0$ and halves the learning rate when the monitored loss has not improved for 5\% and 2\% of the iterations, respectively. All walnut runs use the Adam optimizer, gradient-norm clipping at 1, and do not enforce nonnegativity of the INR output. The gradient approximation and ADMM use the minibatch size $|I|=\lfloor n/512\rfloor$ ($\mathrm{USF}=512$), and ADMM uses $J=5$ CGLS iterations and the tolerance $\epsilon=10^{-10}$. Ray tracing uses 512 rays per iteration with 794 samples per ray (4096 rays and 100,000 iterations in Section~\ref{sec:views_results}). For the chicken bone dataset, ray tracing uses 1355 samples per ray, and all settings not listed in Table~\ref{tab:hparams_chicken} are as for the walnut dataset.

\bibliographystyle{IEEEtran}
\bibliography{refs}

\end{document}